\documentclass[11pt]{article}
\usepackage[T1]{fontenc}
\usepackage[utf8]{inputenc}
\usepackage{lmodern}
\usepackage[a4paper,margin=27mm]{geometry}
\usepackage{amsmath,amssymb,amsthm,mathtools,booktabs}
\usepackage{microtype}
\makeatletter
\newcommand{\makepreprinttitle}{%
  \begingroup
  \let\@fnsymbol\@arabic
  \maketitle
  \endgroup}
\makeatother
\newcommand{\Ftwo}{\mathbb F_2}
\newcommand{\GF}{\operatorname{GF}}
\newcommand{\Tr}{\operatorname{Tr}}
\newcommand{\rank}{\operatorname{rank}}
\newcommand{\nnz}{\operatorname{nnz}}
\newcommand{\softO}{\widetilde O}
\newcommand{\softTheta}{\widetilde\Theta}
\numberwithin{equation}{section}
\usepackage{graphicx}
\usepackage{placeins}
\usepackage{float}

\usepackage[hidelinks,unicode]{hyperref}

\newtheorem{theorem}{Theorem}[section]
\newtheorem{corollary}[theorem]{Corollary}
\newtheorem{lemma}[theorem]{Lemma}
\newtheorem{proposition}[theorem]{Proposition}
\title{Exact Reed--Solomon Completion from Partial-Bit Observations}
\author{Mingjie Hu\thanks{School of Mathematical Sciences, Peking University.}}
\date{December 13, 2026}
\hypersetup{pdftitle={Exact Reed--Solomon Completion from Partial-Bit Observations},pdfauthor={Mingjie Hu}}
\begin{document}
\makepreprinttitle
\begin{abstract}
Partial-bit Reed--Solomon observations can be represented by local binary affine
lists. We study exact completion when these lists are supplied by subspace
bases. An additive interpolant and affine-basis lifting compute inconsistency,
or one compatible polynomial and the exact binary dimension, without expanding
the local lists or enumerating the polynomial candidates. At $v$ distinct
supplied nodes, let the degree bound be $d$, put $D=d-1$, and let
$b_p\leq b$ be the local dimensions. Write $L=2^b$ and
$\Delta=\sum_p(b-b_p)$. For $v>LD$, a power-of-two multiplicity
$\mu\leq v$ satisfying $\mu[2(v-LD)+\Delta]>v-D$ gives deterministic bit cost
$\mu v\,\operatorname{poly}(m,\log(v+2))$ over $\GF(2^m)$.
When $m=O(\log v)$, this is
$\softO(v[1+(2\varepsilon+\eta)^{-1}])$, with
$\varepsilon=1-LD/v$ and $\eta=\Delta/v$.
An infinite heterogeneous family admits a quasi-linear bound under this
condition where the uniform-dimension estimate of the same construction is
quadratic. A trace construction attains the boundary of the multiplicity-one
dimension guarantee. The proof specifies the compact interpolation input,
inseparability reduction, exact extraction, and full Reed--Solomon
reconstruction using classical fast algebraic kernels.
\end{abstract}

\section{Introduction}\label{sec:intro}

A partially erased Reed--Solomon (RS) symbol still carries information in its
visible bits. Keeping those bits gives a local affine subspace of possible
symbol values. The compatible codewords form a binary affine space, so exact
recovery asks for consistency, one complete codeword, and the dimension of the
remaining ambiguity. The computational issue is to obtain this output while
preserving the compact description of the local information.

\paragraph{Main contribution.}
We give a deterministic completion theorem for arbitrary distinct supplied
evaluation points and binary affine lists represented by bases
(Theorem~\ref{cor:dimension-sensitive}). The construction uses a low-width
additive interpolant and extracts an affine origin and directions, which are
then intersected with every original list. A list of dimension $b_p$ enters
through $b_p$ basis vectors, and a candidate space of dimension $k$ is carried
by an origin and $k$ directions. This keeps both stages compact even when
the corresponding explicit lists contain exponentially many elements.

Two further results describe the scope of this algorithm. The multiplicity
analysis retains the sum of the actual local dimensions, yielding a bound
controlled jointly by the rate gap and the average dimension deficit.
Proposition~\ref{prop:dimension-family} gives an infinite family on which this
refinement changes the upper bound of the same construction from quadratic
to quasi-linear. Proposition~\ref{prop:sharpness} gives a trace-based equality
construction showing that the multiplicity-one dimension guarantee is sharp
for general local binary subspaces.

\paragraph{Relation to earlier work.}
Bit-level constraints and subspace subcodes are established models:
Moon--Budge~\cite{moon} use trace equations and Frobenius augmentation,
and generalized subspace subcodes describe position-dependent local
spaces~\cite{berger,couvreur}. Multiplicity interpolation~\cite{gs},
fast interpolation bases~\cite{jnsv}, power-series root algorithms~\cite{nrs},
and linearized equations with affine solution spaces~\cite{gx} supply the
main algebraic ingredients. Our technical contribution is the complete
specialization to basis-supplied binary affine lists: construct a bounded-width
interpolation problem, remove inseparability by coefficient residues, lift an
affine basis, and recover the exact solution dimension after enforcing all
original constraints. Section~\ref{sec:comparison} identifies the cost saved
relative to specified explicit-list and generic-root formulations.

The central result is a complete complexity guarantee for this compressed
input and output. Its comparison with other methods depends on their input
representation and applicable parameter range. In particular, generic
list methods already have quasi-linear size dependence for fixed local
dimension, and short displacement generators can give quasi-linear
structured solves. The geometric-support trace construction and its classical
same-order alternative are recorded in Appendix~\ref{app:trace}.

Section~\ref{sec:formulation} states the main result and the RS reduction.
Sections~\ref{sec:additive} and~\ref{sec:complete} prove the interpolation,
extraction, multiplicity and boundary results. Section~\ref{sec:comparison}
compares the relevant formulations, and Section~\ref{sec:validation}
reports exact verification and further directions.

\section{Problem and principal result}\label{sec:formulation}

\subsection{Recovery from compressed affine lists}\label{aff:sec:model}

The field $F=\GF(2^m)$ and a binary basis are supplied. Arithmetic in $F$ has
bit cost polynomial in $m$; constructing or enumerating the field is not part
of the algorithm. At $v\leq 2^m$ distinct supplied points $x_p$, the input gives
$a_p\in F$ and an independent binary basis of a subspace $U_p\subseteq F$.
Write $b_p=\dim_{\Ftwo}U_p$. The solution set is
\begin{equation}\label{aff:eq:problem}
 \mathcal S=\{R\in F[X]:\deg R<d,\quad R(x_p)\in a_p+U_p\ (1\leq p\leq v)\}.
\end{equation}
It is a binary affine space when nonempty. The requested output is either
inconsistency, or one polynomial and its exact binary affine dimension.
A full basis of the output space is optional. Local subspace constraints and
their elimination are established models~\cite{berger}; here the issue is
the cost of a complete exact solve from the compressed input.

The bounds in this affine-list construction retain polynomial dependence on
$m$ explicitly. In particular, $v\,\operatorname{poly}(m,\log(v+2))$
has quasi-linear size dependence when $m=O(\log(v+2))$.

Here $\softO$ suppresses polylogarithmic factors in the size parameters;
the displayed bit bounds retain polynomial dependence on $m$. Fix a feasible
matrix multiplication exponent $2<\omega<3$. Fast polynomial and evaluation
routines are used in forms valid in characteristic two~\cite{cantor,bostanSchost}.

Put $D=d-1$ and $L=2^b$, where $b_p\leq b\leq m$, and define
\begin{equation}\label{eq:dimension-deficit}
 \Delta=\sum_{p=1}^{v}(b-b_p),\qquad
 \varepsilon=1-\frac{LD}{v}>0,\qquad \eta=\frac{\Delta}{v}.
\end{equation}

\begin{theorem}[Exact completion from compact affine lists]\label{cor:dimension-sensitive}
In problem~\eqref{aff:eq:problem}, let $2\leq d\leq v$, $b_p\leq b\leq m$,
$D=d-1$, and $L=2^b$, with $v>LD$. For $\mu=2^\ell\leq v$, put $J=b+\ell$.
If
\begin{equation}\label{eq:dimension-condition}
 (2\mu-1)v+\mu\Delta>(2\mu L-1)D,
 \qquad\Longleftrightarrow\qquad
 \mu[2(v-LD)+\Delta]>v-D.
\end{equation}
then a deterministic algorithm returns inconsistency, or one solution and
the exact binary affine dimension, in
$\mu v\,\operatorname{poly}(m,\log(v+2))$ bit operations. A nonempty solution
space has dimension at most $J$.

Choose the least power of two strictly exceeding
\begin{equation}\label{eq:dimension-choice}
 \frac{v-D}{2(v-LD)+\Delta}.
\end{equation}
This choice is at most $v$ and gives deterministic bit cost
\begin{equation}\label{eq:dimension-cost}
 v\left(1+\frac{1}{2\varepsilon+\eta}\right)
 \operatorname{poly}(m,\log(v+2)).
\end{equation}
For $m=O(\log(v+2))$, the bound is
$\softO(v[1+(2\varepsilon+\eta)^{-1}])$.

\end{theorem}

The proof is in Subsection~\ref{sec:dimension-refinement}. When the average
deficit $\eta$ is bounded below by a positive constant, the bound is
quasi-linear even as $\varepsilon$ tends to zero. If every $b_p=b$, the
uniform gap dependence remains. The case $d=1$ is direct affine intersection,
as described after Corollary~\ref{aff:cor:uniform}.

\subsection{Ordinary erasure reduction to affine lists}\label{aff:sec:rs}

Consider a code with $r$ consecutive moment checks at $n<2^m$ distinct points,
\begin{equation}\label{aff:eq:code}
 \mathcal C=\{c\in F^n:\ \sum_{p=1}^n\eta_pc_px_p^j=0\ (0\leq j<r)\},
 \qquad \eta_p\ne0.
\end{equation}
Trusted visible bits and a supplied erasure mask give local affine spaces
$a_p+S_p$. Let $E=\{p:S_p\ne\{0\}\}$ and $v=|E|$.
If $v\leq r$, ordinary erasure elimination gives at most one field-valued
completion, which is checked against every visible bit. The remaining case
has $d=v-r>0$.

Set erased bits to zero in a representative $a$ and solve the syndrome
equations for a particular correction $e^0$, supported on $E$. Put
$P_E(X)=\prod_{p\in E}(X-x_p)$ and
\begin{equation}\label{aff:eq:rsreduction}
 \mu_p=\frac{1}{\eta_pP_E'(x_p)},\qquad
 e_p=e_p^0+\mu_pR(x_p),\quad\deg R<d,\qquad
 R(x_p)\in \frac{e_p^0}{\mu_p}+\frac{S_p}{\mu_p}.
\end{equation}
For $k\leq v-2$, Lagrange interpolation gives
$\sum_{p\in E}x_p^k/P_E'(x_p)=0$. Thus the homogeneous part satisfies all
$r$ moment checks. Evaluation is injective and has field dimension $d$,
so it is the full homogeneous solution space. Fast Vandermonde solves,
transposed evaluation, and derivative evaluation construct this reduction
in $n\,\operatorname{poly}(m,\log(n+2))$ bit operations~\cite{bostanSchost}.
It is an affine bijection, so the exact dimension is preserved. After applying
Theorem~\ref{aff:thm:weighted}, Corollary~\ref{aff:cor:uniform}, or
Theorem~\ref{cor:dimension-sensitive}, one final evaluation
and addition return all $n$ codeword symbols at an additional
$n\,\operatorname{poly}(m,\log(n+2))$ bit cost.

With multiplicity $\mu$, the complete bit cost is therefore
$n\,\operatorname{poly}(m,\log(n+2))+\mu v\,\operatorname{poly}(m,\log(v+2))$,
including syndrome construction, particular correction, transformed list
bases, exact dimension, and a complete codeword.

\section{Additive interpolation and exact extraction}\label{sec:additive}

\subsection{The weighted condition}\label{sec:weighted-condition}

\begin{theorem}[Weighted recovery condition]\label{aff:thm:weighted}
Assume $d\geq2$. Suppose a supplied subset $I$ has size $w$ and an integer
$0\leq B\leq m$ satisfies
\begin{equation}\label{aff:eq:weighted}
 2^B(d-1)<w,\qquad
 (B+1)w-\sum_{p\in I}b_p>(2^{B+1}-1)(d-1).
\end{equation}
Then problem~\eqref{aff:eq:problem} has a deterministic algorithm with bit cost
$v\,\operatorname{poly}(m,\log(v+2))$. A nonempty solution space has binary
dimension at most $B$. All original points, including those outside $I$,
are enforced in the output. No common local subspace or arrangement of the
points is required.
\end{theorem}

\begin{corollary}[Uniform local dimension]\label{aff:cor:uniform}
If $1\leq d\leq v$, $b_p\leq b\leq m$, and
\begin{equation}\label{aff:eq:uniform}
 v>(2^{b+1}-1)(d-1),
\end{equation}
the same complexity bound holds, and a nonempty solution space has dimension
at most $b$.
\end{corollary}
For $d\geq2$, take $I$ to be all points and $B=b$. For $d=1$, intersect the
affine lists as binary systems in the single constant coefficient. This costs
$O(vm^3)$ bit operations and gives dimension at most $\min_p b_p$.
The endpoints $b=0$ and $d=1$ therefore include ordinary unique interpolation
and direct intersection, respectively.

The weighted condition is a sufficient criterion, not a characterization of
recoverability. It can be searched without enumerating subsets: sort the
points by $b_p$ and test every prefix for $B=0,\ldots,m$. For a fixed prefix
size $w$, these are the smallest possible $\sum b_p$, so any subset meeting
\eqref{aff:eq:weighted} has a prefix of the same size that also meets it.
Counting dimensions and scanning prefixes costs $v\,\operatorname{poly}(m)$.

\subsection{Additive interpolation from bases}\label{aff:sec:interpolation}

Put $D=d-1$ and $S_B=2^{B+1}-1$. Construct
\begin{equation}\label{aff:eq:interpolant}
 F(X,Y)=A(X)+\sum_{j=0}^{B}B_j(X)Y^{2^j},\qquad
 \deg A<w,\quad \deg B_j<w-2^jD.
\end{equation}
For each $p\in I$, impose $F(x_p,a_p)=0$ and, for every supplied basis
vector $u$ of $U_p$, impose
\begin{equation}\label{aff:eq:constraints}
 \sum_{j=0}^{B}B_j(x_p)u^{2^j}=0.
\end{equation}
There are $\sigma=w+\sum_{p\in I}b_p$ scalar equations over $F$, whereas the
number of coefficient variables is $(B+2)w-S_BD>\sigma$ by
\eqref{aff:eq:weighted}. Hence a nonzero $F$ exists. Its $B_j$ cannot all vanish:
otherwise $A$ has $w$ distinct roots and degree $<w$.

Additivity in $Y$ implies that these basis equations cover each entire local
list. For every $R\in\mathcal S$, the polynomial $F(X,R(X))$ has degree $<w$
and vanishes at the $w$ interpolation points. Consequently
\begin{equation}\label{aff:eq:identity}
 F(X,R(X))=0.
\end{equation}
As a nonzero polynomial in $Y$ over $F(X)$, $F$ has degree at most $2^B$.
It has at most $2^B$ polynomial roots. Since $\mathcal S$ is binary affine,
this also proves the claimed dimension bound.

For fast construction use the general interpolation-basis interface of
Jeannerod--Neiger--Schost--Villard~\cite[Theorem 1.5 and Proposition 3.1]{jnsv}.
The matrix $E$ has $B+2$ rows and $\sigma$ explicitly constructed columns:
\begin{equation}\label{aff:eq:columns}
 (1,a_p,a_p^2,\ldots,a_p^{2^B})^{\mathsf T},\qquad
 (0,u,u^2,\ldots,u^{2^B})^{\mathsf T}.
\end{equation}
The accompanying Jordan matrix is diagonal, with the relevant $x_p$ repeated
for each column. Equal nodes are grouped; all blocks have size one. Use shift
\begin{equation}\label{aff:eq:shift}
 (0,D,2D,\ldots,2^BD),\qquad \xi=S_BD<2w.
\end{equation}
The last inequality follows from $2^BD<w$. A relation satisfying
\eqref{aff:eq:interpolant} has shifted degree $<w$. The predictable-degree
property of a shifted reduced basis guarantees a basis row of shifted
degree $<w$, which is the required interpolant. The field-operation cost is
\begin{equation}\label{aff:eq:interpolationCost}
 \softO\big((B+2)^{\omega-1}(\sigma+\xi)\big),\qquad
 \sigma\leq w(m+1),\quad 2<\omega<3.
\end{equation}
Constructing $E$ by successive squarings costs $O(w(m+1)(B+1))$ field
operations. The sparse exponent set $\{0,1,2,4,\ldots\}$ is not closed under
division; therefore the more specialized multivariate reduction in
\cite[Proposition 2.1]{jnsv} is not the interface used here.

\subsection{Exact extraction by affine-basis lifting}\label{aff:sec:lifting}

We give a proof using classical simple-root lifting. Newton lifting and
changing the expansion point are standard tools in this setting~\cite{nrs}.
Two additional steps preserve the compact affine representation: remove
inseparability by coefficient residues, and lift a binary basis of initial
roots instead of enumerating all roots.

Let $t$ be the smallest index for which $B_t\ne0$, and put $u=2^t$. Over the
perfect field $F$, every coefficient polynomial has the unique decomposition
\begin{equation}\label{aff:eq:residues}
 P(X)=\sum_{h=0}^{u-1}X^hP_h(X)^u.
\end{equation}
It is computed by grouping exponents modulo $u$ and applying inverse
Frobenius to coefficients. Choose a residue $h$ in which $(B_t)_h\ne0$.
Equation~\eqref{aff:eq:identity} implies the necessary equation
\begin{equation}\label{aff:eq:separable}
 G(X,R)=C(X)+\sum_{i=0}^{B-t}D_i(X)R^{2^i}=0,
 \qquad D_0\ne0.
\end{equation}
Here $C=A_h$ and $D_i=(B_{t+i})_h$. We retain this one residue equation;
the final original-list check will remove any additional candidates.

Since $\deg D_0<w$, one of the $w$ selected points has $D_0(c)\ne0$.
Find it by multipoint evaluation and set $T=X-c$. The initial equation
\begin{equation}\label{aff:eq:initial}
 C(c)+\sum_iD_i(c)z^{2^i}=0
\end{equation}
is an affine binary system on $m$ coordinates. Solve it in $O(m^3)$ bit
operations after constructing its matrix by field arithmetic. It is either
inconsistent or has an origin and $\kappa\leq B-t\leq B$ independent binary
directions. The bound follows from its nonzero derivative $D_0(c)$ and
degree at most $2^{B-t}$.

Each initial root has a unique power-series lift. If $P$ solves the shifted
equation modulo $T^a$, then, with $a'=\min(2a,d)$, use
\begin{equation}\label{aff:eq:hensel}
 P_{\rm new}=P+\frac{G(c+T,P)}{D_0(c+T)}\pmod{T^{a'}}.
\end{equation}
The denominator is a unit. Writing the correction as $H$ gives
$G(P+H)=G(P)+D_0H+\sum_{i\geq1}D_iH^{2^i}$. The first two terms cancel,
and the remaining terms have valuation at least $2a$. Uniqueness follows
because a nonzero difference with valuation $h$ has a nonzero linear term
of valuation $h$ and all higher terms have larger valuation.

Lift one affine origin by~\eqref{aff:eq:hensel} and the $\kappa$ directions using
the homogeneous equation. Additivity and uniqueness show that these lifts
represent every initial root with only $\kappa$ binary parameters. Truncate
to precision $d$ and shift back to $X$. Every true solution of degree $<d$
is among these polynomials, although a truncated candidate need not satisfy
\eqref{aff:eq:separable} as a polynomial identity.

For completeness, coefficient shifts are fast in characteristic two. Split
$P=P_0+X^{2^s}P_1$ at a power of two and recurse, using
$(T+c)^{2^s}=T^{2^s}+c^{2^s}$. This costs $O(w\log(w+2))$ field operations
without factorial division. Inverse Frobenius, multipoint evaluation,
truncated multiplication, and unit inversion have the usual polynomial
cost in $m$ and quasi-linear size dependence~\cite{cantor,bostanSchost}. Across doubling
precisions and $\kappa+1$ lifts, an available upper bound is
\begin{equation}\label{aff:eq:liftCost}
 \softO\big((\kappa+1)(B+1)m(w+d)\big)
 \quad\hbox{field operations}.
\end{equation}
The bound includes preparing and shifting the coefficient polynomials.

Finally evaluate the origin and directions at all $v$ original points.
Reduce each value modulo a basis of $U_p$. This produces at most $vm$ binary
equations on $\kappa$ parameters. Binary elimination determines
inconsistency or a parameter offset and dimension $\kappa-\rank H$.
The parameterization is injective because evaluation at $c$ recovers the
initial root. Hence this is the exact dimension of~\eqref{aff:eq:problem}.
Evaluation costs $\softO((\kappa+1)(v+d))$ field operations; local binary
basis reduction and elimination cost $O(vm^3+vm\kappa^2)$ bit operations.
Together with~\eqref{aff:eq:interpolationCost}, this proves
Theorem~\ref{aff:thm:weighted}.

\section{Multiplicity bounds and sharpness}\label{sec:complete}

\subsection{A wider range through additive multiplicities}\label{sec:multiplicity}

Higher multiplicity enlarges the recovery range while retaining the affine
representation. Multiplicity interpolation is classical~\cite{gs}; here its
conditions are imposed on the supplied binary bases.

\begin{theorem}[Multiplicity recovery]\label{thm:multiplicity}
In problem~\eqref{aff:eq:problem}, assume $2\leq d\leq v$ and $b_p\leq b\leq m$.
Put $D=d-1$ and $L=2^b$. Let $\mu=2^\ell\leq v$ and $J=b+\ell$. If
\begin{equation}\label{eq:multiplicity-condition}
 (2\mu-1)v>(2\mu L-1)D,
\end{equation}
there is a deterministic algorithm returning inconsistency or one solution
and the exact binary affine dimension, in
$\mu v\,\operatorname{poly}(m,\log(v+2))$ bit operations.
A nonempty solution space has dimension at most $J$.
\end{theorem}

\begin{proof}
Construct the additive interpolant
\begin{equation}\label{eq:multiplicity-interpolant}
 \mathcal Q(X,Y)=A(X)+\sum_{j=0}^{J}B_j(X)Y^{2^j},\qquad
 \deg A<\mu v,\quad \deg B_j<\mu v-2^jD.
\end{equation}
Let $\mathcal B_p$ be the supplied basis of $U_p$. For every $p$ and Hasse
derivative order $0\leq i<\mu$, impose
\begin{equation}\label{eq:multiplicity-jets}
 \begin{split}
 A^{[i]}(x_p)+\sum_jB_j^{[i]}(x_p)a_p^{2^j}&=0,\\
 \sum_jB_j^{[i]}(x_p)u^{2^j}&=0\qquad(u\in\mathcal B_p).
 \end{split}
\end{equation}
Writing $P=\prod_p(X-x_p)$, also require
\begin{equation}\label{eq:multiplicity-divisibility}
 P^{\mu-2^j}\mid B_j\qquad(0\leq j<\ell).
\end{equation}
The raw coefficient count is $(J+2)\mu v-(2\mu L-1)D$.
The number of scalar conditions is at most
\begin{equation}\label{eq:multiplicity-count}
 \sigma=\mu\sum_p(1+b_p)+v\sum_{j<\ell}(\mu-2^j)
 \leq v(\mu J+1).
\end{equation}
Their difference is positive by~\eqref{eq:multiplicity-condition}.
All coefficient bounds are positive because this condition implies $v>LD$.
Thus a nonzero $\mathcal Q$ exists, and it depends on $Y$: otherwise $A$
would have $v$ roots of multiplicity $\mu$ despite degree $<\mu v$.

For fast construction, the general interface of~\cite{jnsv} has $J+2$ rows.
Each vector $(1,a_p,a_p^2,\ldots,a_p^{2^J})^{\mathsf T}$ or
$(0,u,u^2,\ldots,u^{2^J})^{\mathsf T}$ supplies a
Jordan block of size $\mu$ at its node. The corresponding part of $E$ has
that vector in its first column and zero remaining columns. Each condition
on $B_j$ in~\eqref{eq:multiplicity-divisibility} supplies a coordinate vector
and a block of size $\mu-2^j$. Equal eigenvalues are grouped and block sizes
ordered in the standard representation. The shift sum is
$\xi=(2\mu L-1)D<2\mu v$, so the interpolation cost is
\begin{equation}\label{eq:multiplicity-cost}
 \softO\big((J+2)^{\omega-1}(\sigma+\xi)\big)
 \quad\text{field operations}.
\end{equation}
Constructing $E$ costs $O((J+2)\sigma)$ operations and is included.

The only nonzero positive-order Hasse $Y$-derivative of $Y^{2^j}$ has order
$2^j$. Therefore~\eqref{eq:multiplicity-jets} and
\eqref{eq:multiplicity-divisibility} give total multiplicity at least $\mu$
at every allowed pair $(x_p,y)$: all mixed derivatives of total order less
than $\mu$ vanish. For any compatible $R$, substitution makes
$\mathcal Q(X,R(X))$ vanish to order at least $\mu$ at every $x_p$.
Its degree is $<\mu v$, so it vanishes identically. Its $Y$-degree bounds the
binary solution dimension by $J$.

Apply the coefficient-residue reduction of Subsection~\ref{aff:sec:lifting}.
It gives a necessary additive equation $G=C+\sum_iD_iR^{2^i}=0$ with
$D_0\ne0$ and $\deg D_0<\mu v$. A suitable expansion point may now lie
outside $F$. Construct
$K=F[z]/(z^2+z+\kappa)$, choosing $\kappa$ with absolute trace one by
testing the supplied binary basis. Since $|K|\geq\mu v$, evaluating $D_0$
at $\mu v$ distinct explicitly encoded elements of $K$ finds a point $c$
where $D_0(c)\ne0$. This costs $\mu v\,\operatorname{poly}(m,\log(v+2))$.

The initial equation over $K$ is binary affine on $2m$ coordinates, with at
most $J$ directions. Lift an origin and its directions by
\eqref{aff:eq:hensel}, truncate to degree $<d$, and shift back. Coefficient
membership in $F$ and all original lists are then imposed as binary
equations on these parameters. Evaluation at $c$ recovers the initial value,
so the representation is injective and final elimination gives the exact
dimension. All true solutions survive, and every retained polynomial is a
solution of the original problem.

For the remaining cost, write $N=\mu v$ and let $k\leq J$ be the number of
lifted directions. Coefficient-residue reduction, Taylor shifts, and expansion
point selection cost $\softO((J+1)mN)$ operations in $F$ or $K$.
The initial binary solve has polynomial cost in $m$. Across all doubling
precisions, lifting costs
$\softO((k+1)(J+1)m(N+d))$ field operations; Frobenius substitution is
performed sparsely, without expanding a dense polynomial in $Y$.
Final evaluation costs $\softO((k+1)(v+d))$ field operations.
Echelon forms for the local bases, coefficient membership, and elimination
on the $k$ parameters cost $O((v+d)m^3)$ bit operations.
Since $J\leq2m$ and $d\leq v$, these costs and
\eqref{eq:multiplicity-cost} give the stated bound.
\end{proof}

For $v>LD$, choose the least power of two strictly exceeding
\begin{equation}\label{eq:multiplicity-choice}
 \frac{v-D}{2(v-LD)}.
\end{equation}
To see that it is at most $v$, write this ratio as $a$. If $a<1$ choose
$\mu=1$; otherwise minimality gives $\mu\leq2a=(v-D)/(v-LD)\leq v-D<v$,
using the positive integer gap $v-LD\geq1$.
If $\varepsilon=1-LD/v>0$, this choice is
$O(1/\varepsilon)$. For $m=O(\log(v+2))$, Theorem~\ref{thm:multiplicity}
therefore gives $\softO(v/\varepsilon)$ bit operations. A fixed positive
gap, or an inverse-polylogarithmic gap, gives quasi-linear size dependence;
a one-node gap may require quadratic cost. Taking $\mu=1$ recovers the
uniform condition in Corollary~\ref{aff:cor:uniform}.

\begin{figure}[tbp]
\centering
\includegraphics[width=.84\linewidth]{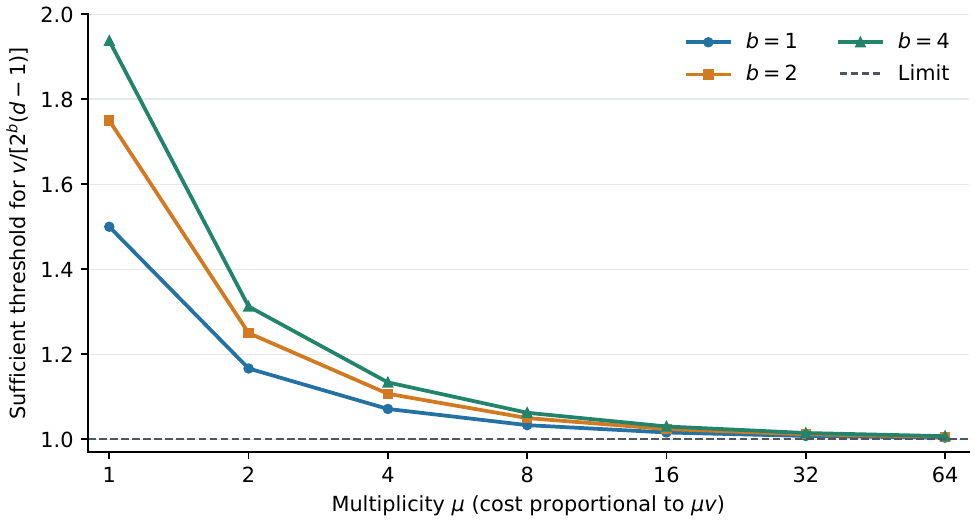}
\caption{Theoretical sufficient threshold for multiplicity recovery,
normalized by $2^b(d-1)$. Recovery is guaranteed when
$v/[2^b(d-1)]$ lies strictly above the relevant curve.
The threshold is $(2\mu L-1)/[L(2\mu-1)]$ and tends to one;
the cost factor grows as $\mu$. These are sufficient conditions, not
measured runtimes or recovery probabilities.}\label{fig:multiplicity-threshold}
\end{figure}

\subsection{Proof of the principal bound and a heterogeneous family}\label{sec:dimension-refinement}

\begin{proof}[Proof of Theorem~\ref{cor:dimension-sensitive}]
Use the interpolant and constraints of Theorem~\ref{thm:multiplicity}.
The exact number of imposed scalar equations, before eliminating dependencies,
is
\begin{equation}\label{eq:dimension-count}
 \begin{split}
 C&=(J+2)\mu v-(2\mu L-1)D,\\
 \sigma&=\mu\sum_p(1+b_p)+v\sum_{j<\ell}(\mu-2^j)
       =v(\mu J+1)-\mu\Delta,\\
 C-\sigma&=(2\mu-1)v+\mu\Delta-(2\mu L-1)D.
 \end{split}
\end{equation}
The last line is positive by~\eqref{eq:dimension-condition}. Since $v>LD$,
all coefficient bounds are positive. The remaining interpolation, extraction,
and original-list filtering steps of that proof apply unchanged. In particular,
the cost remains $\mu v\,\operatorname{poly}(m,\log(v+2))$, including exact
dimension. The ratio in~\eqref{eq:dimension-choice} is no larger than
the uniform ratio~\eqref{eq:multiplicity-choice}, so the chosen power of two
is at most $v$. The least-power-of-two rule gives
\begin{equation}\label{eq:dimension-mu-bound}
 \mu\leq\max\left\{1,\frac{2(v-D)}{2(v-LD)+\Delta}\right\}
 \leq\max\left\{1,\frac{2}{2\varepsilon+\eta}\right\},
\end{equation}
which proves the bound.
\end{proof}

This refinement uses the existing condition count more precisely. If
$\eta$ stays above a positive constant, the cost is quasi-linear even
when $\varepsilon$ tends to zero. If all $b_p=b$, then $\Delta=0$ and
the uniform gap dependence is recovered. A complete $n$-symbol RS output
also includes the reduction and synthesis cost in
Subsection~\ref{aff:sec:rs}.

\begin{proposition}[A heterogeneous near-threshold family]\label{prop:dimension-family}
For every integer $b\geq2$, put
\begin{equation}\label{eq:dimension-family}
 L=2^b,\quad D=L,\quad v=L^2+1,\quad d=L+1,\quad
 F=\GF(2^{2b+1}),\quad s=L^2/4.
\end{equation}
At $s$ nodes let $b_p=b-1$, and at all other nodes let $b_p=b$.
The distinct nodes, offsets, and local subspaces can otherwise be arbitrary.
The uniform choice~\eqref{eq:multiplicity-choice} gives $\mu=L^2/2$,
whereas Theorem~\ref{cor:dimension-sensitive} gives $\mu=4$.
Their complete upper bounds are respectively $\softO(v^2)$ and
$\softO(v)$; the latter bounds the affine dimension by $b+2$.
\end{proposition}

\begin{proof}
There are enough nodes in $F$, and $m=2b+1=O(\log v)$. Here
$v-LD=1$, $\Delta=s$, and $\eta\longrightarrow1/4$.
The uniform ratio is $(L^2-L+1)/2$, whose least strictly larger power
of two is $L^2/2$. The refined ratio is
$(L^2-L+1)/(L^2/4+2)$, strictly between two and four for $L\geq4$.
At $\mu=4$ the coefficient surplus is $L+7>0$.

The multiplicity-one weighted criterion~\eqref{aff:eq:weighted}
does not cover a subset of these nodes. For a subset of size $w$ containing
$r$ of the smaller lists, its dimension sum is $bw-r$. If its chosen
parameter is $B\leq b-2$, the surplus $(B+1)w-(bw-r)$ is nonpositive.
For $B=b-1$ it is $r\leq s<(L-1)D$; for $B=b$ it is
$w+r\leq v+s<(2L-1)D$. For $B\geq b+1$, the degree condition
$2^BD<w$ fails since $2^BD\geq2L^2>v$. Thus no subset satisfies
that earlier criterion.
\end{proof}

All lists in this family have positive dimension. For example, $b=3$
gives $v=65$, $d=9$, sixteen dimension-two lists and forty-nine
dimension-three lists: the two multiplicity choices are $32$ and $4$.
The comparison concerns the stated sufficient-condition upper bounds;
it is not a measured runtime ratio or a separation from all other solvers.

\paragraph{Factored expansion-point selection.}
Some extraction work can also use the known factors explicitly.
For $j<\ell$, write
\begin{equation}\label{eq:factored-coefficients}
 B_j=P^{\mu-2^j}C_j,\qquad \deg C_j<2^j(v-D).
\end{equation}
Let $t$ be the smallest index with $B_t\ne0$ and set $u=2^t$.
Choose a nonzero coefficient residue modulo $u$ in the
inverse-Frobenius reduction of Subsection~\ref{aff:sec:lifting}.
The resulting separable linear coefficient has the form
\begin{equation}\label{eq:factored-residue}
 D_0=
 \begin{cases}
 P^{\mu/u-1}H,&t<\ell,\quad \deg H<v-D,\\
 H,&t\geq\ell,\quad \deg H<v,
 \end{cases}
 \qquad H\ne0.
\end{equation}
Indeed, if $t<\ell$, decompose
$C_t=\sum_{h=0}^{u-1}X^hC_{t,h}^{u}$ and use
$P^{\mu-u}=(P^{\mu/u-1})^u$. For $t\geq\ell$, divide the
degree bound on $B_t$ by $u\geq\mu$.
Given this quotient and a nonzero residue, evaluating $P$ and $H$
at $2v$ distinct elements of the quadratic extension finds a point with
$D_0(c)\ne0$: their combined zero set has fewer than $2v$ elements.
This selection costs $v\,\operatorname{poly}(m,\log(v+2))$.
Constructing the quotient and residue and processing the other coefficients
retain their costs in Theorem~\ref{thm:multiplicity}.

\subsection{Sharpness of the multiplicity-one dimension cap}\label{sec:sharpness}

\begin{samepage}
\begin{proposition}\label{prop:sharpness}
For every $b\geq1$ there are infinitely many instances with $b_p=b$ and
\begin{equation}\label{eq:sharpness}
 v=(2^{b+1}-1)(d-1)
\end{equation}
whose solution space has binary dimension at least $b+1$.
\end{proposition}
\end{samepage}
\begin{proof}
Choose $t\geq b+1$, put $D=2^t$, and take $K_0=\GF(D)\subset F=\GF(D^2)$,
with $d=D+1$. The relative trace $H(X)=X^D+X$ maps $F$ onto $K_0$, with
$D$ elements in each fiber. Let $V\subset K_0$ have binary dimension $b+1$,
and use nodes
\begin{equation}\label{eq:sharp-nodes}
 E=\{x\in F:H(x)\in V\setminus\{0\}\},\qquad
 U_x=\{a^2+H(x)a:a\in V\}.
\end{equation}
There are $(2^{b+1}-1)D$ nodes. At a node with $s=H(x)\ne0$, the map
$a\mapsto a^2+sa$ has kernel $\{0,s\}$ on $V$, so $\dim U_x=b$.
For every $a\in V$, the polynomial
\begin{equation}\label{eq:sharp-solutions}
 R_a(X)=aH(X)+a^2
\end{equation}
has degree $<d$ and satisfies all lists. These polynomials form a binary
space of dimension $b+1$, since the $X^D$ coefficient recovers $a$.
Letting $t$ increase gives the claimed infinite family.
\end{proof}

Together with Corollary~\ref{aff:cor:uniform}, this proves sharpness of its
dimension cap for general binary subspaces. For the same equality family,
$\mu=2$ meets~\eqref{eq:multiplicity-condition} and permits dimension $b+1$.
The wider algorithm thus handles these instances. The construction concerns
general local subspaces; it imposes neither coordinate erasures in one common
basis nor a lower bound on decoding time.

\section{Comparison with prior methods}\label{sec:comparison}

\subsection{What the complete theorem adds}\label{sec:contribution-map}

The comparison starts with the same basis-supplied lists and requests
inconsistency, or one polynomial and the exact binary affine dimension.
The following separates established tools from the steps analyzed here.

\begin{center}
\small
\begin{tabular}{p{.43\linewidth}p{.50\linewidth}}
\toprule
Earlier tool or model & Step developed for the present completion problem \\
\midrule
Bit-level equations and subspace subcodes~\cite{moon,berger,couvreur}
& A complete deterministic cost bound from the local bases to exact affine output. \\
Multiplicity interpolation and fast interpolation bases~\cite{gs,jnsv}
& Basis constraints, additive coefficient widths and divisibility conditions;
actual dimensions determine the multiplicity. \\
Power-series roots and affine linearized spaces~\cite{nrs,gx}
& Residue reduction and lifting of one origin and binary directions, followed
by exact intersection with all lists. \\
\bottomrule
\end{tabular}
\end{center}

The first row identifies the problem representation; the latter rows identify
the computational ingredients. The resulting theorem includes building these
representations, handling inseparability and rank deficiency, and reconstructing
the requested output. The interpolation-basis and power-series kernels retain
their classical complexity bounds.

\subsection{Where the specified formulations differ}\label{sec:cost-separation}

Proposition~\ref{aff:prop:family} uses $L=2^k$, $m=4k$,
$n=v=L^4-1$, $d=L^3/4$ and $b_p=k$. Appendix~\ref{app:affine-details}
derives the following complete upper bounds on this common family:
explicit-list interpolation and generic extraction, $\softO(nL^\omega)$;
additive interpolation and generic extraction, $\softO(nL)$;
additive interpolation and affine-basis lifting, $\softO(n)$.
The first saving comes from imposing constraints on a basis; the second comes
from retaining an affine basis during extraction and final verification.
These compare specified combinations of tools, including input construction
and exact dimension, rather than the optimal complexity of every possible
adaptation of those tools.

The heterogeneous family of Proposition~\ref{prop:dimension-family} addresses
a different comparison. It keeps the additive algorithm fixed and improves
the sufficient count used to choose $\mu$. Its quasi-linear bound, compared
with a quadratic uniform-dimension estimate, is therefore a parameter
refinement within this construction.

For bounded $b$, enumerating the local lists has linear size, and the generic
routes above already have quasi-linear bounds. On geometric supports,
Proposition~\ref{prop:mosaic} gives full completion in
$\softO(n(b_{\rm run}+2m)^{\omega-1})$ from the erased-bit runs; the
generators, solve, exact dimension and reconstruction are all counted.
Polylogarithmically many runs already give quasi-linear cost.
The present main theorem instead gives a sufficient guarantee for arbitrary
supplied nodes and local subspaces, controlled by their dimensions.

The dimension boundary is a separate statement. Proposition~\ref{prop:sharpness}
shows that at equality in~\eqref{aff:eq:uniform}, a general local-subspace
instance can have dimension $b+1$. It establishes the limit of that dimension
guarantee; it does not give a decoding-time lower bound.

\section{Verification and further directions}\label{sec:validation}

\subsection{Exact reference checks}\label{sec:affine-check-summary}

The dimension-sensitive reference suite checks 32 complete affine-list inputs
(16 unique, eight ambiguous and eight inconsistent) and eight complete RS
inputs (six unique and two inconsistent) against independent binary
elimination. It also checks five factored expansion-point cases, three
dense-versus-factored interpolation cases and 5760 parameter identities.
All checks pass. Earlier affine-list and multiplicity suites are recorded
separately in Appendix~\ref{app:affine-details}; their test counts are not
combined with these inputs.

The references use dense exact arithmetic to test the construction and output
maps. The asymptotic bounds follow from the fast kernels in the proof.
The bundle includes the reference programs and recorded results.
Appendix~\ref{sec:qr-example} gives a QR recovery illustration of the
complementary trace construction.

\subsection{Conclusion}\label{sec:discussion}

The main result connects compact affine-list input to complete exact RS
output. Basis constraints keep the interpolation width small; affine-basis
lifting keeps extraction and verification compact. Multiplicity broadens the
sufficient range, and the actual local dimensions can reduce the multiplicity
needed near its boundary. The trace equality construction determines where
the multiplicity-one dimension cap ceases to hold.

The main remaining algorithmic question is the dependence on the uniform
gap near $v=2^b(d-1)$ when the dimension deficit is zero. Other directions
are conditions using additional mask structure, a sharper dependence on the
field degree and final affine dimension, and implementations of the fast
kernels for practical comparisons.

\paragraph{AI assistance.}
OpenAI Codex provided substantial assistance with the mathematical construction,
proofs, code, verification, literature comparison, drafting and translation.

\clearpage
\appendix
\section{Trace completion on geometric supports}\label{app:trace}

This appendix records the complementary trace construction on a geometric
support, including its complete-output costs and same-order classical
alternative. Its symbols are local to the appendix; in particular $D$ here
is the degree of a binary closure polynomial, rather than the $d-1$ used in
the affine-list sections.

\subsection{Trace model and algebraic reduction}\label{sec:trace-formulation}

\subsubsection{Model, parameters, and main result}\label{sec:model}

The input supplies a valid representation of $F=\GF(q)$, $q=2^m$, a binary basis
$\gamma_0,\ldots,\gamma_{m-1}$, and a primitive element $\alpha$.
All subsequent per-observation work is counted, with field operations having
bit cost polynomial in $m$. Put $N=q-1$, assume $1\leq r<n\leq N$, and define
the cyclic or shortened code by

\begin{equation}\label{eq:code}
 \mathcal C=\left\{c\in F^n:\ \sum_{p=0}^{n-1}c_px_p^j=0\ (0\leq j<r)\right\},
 \qquad x_p=\alpha^{n-1-p}.
\end{equation}

All visible bits are assumed correct. The input gives their values and all erased
coordinates. The output is either inconsistency, or one compatible full codeword
and the exact binary dimension of all completions.

Fix a primary coordinate with basis value $\beta$. Let $W$ be the span of the
other basis values, so $F=\beta\Ftwo\oplus W$. Let $E$ contain the positions
with at least one erased off-primary bit, and define

\begin{equation}\label{eq:parameters}
 h=|E|,\qquad t=\lceil r/2\rceil,\qquad s=\max(0,h-t),\qquad M=ms.
\end{equation}

For $h>t$, Subsection~\ref{sec:projection} defines a binary matrix $A$ with $M$
columns; write $\rho=\rank_{\Ftwo}A$ and $\chi=M-\rho$, including when its
affine system is inconsistent. For $h\leq t$ put $\chi=0$.
Let $G\in\Ftwo[X]$ be the least common multiple of the minimal polynomials
of $\alpha^j$, $0\leq j<r$, and put

\begin{equation}\label{eq:delta}
 D=\deg G,\qquad \delta=\max(0,n-D).
\end{equation}

Here $\softO$ suppresses factors polynomial in $\log(N+2)$; in particular powers
of $m$ are suppressed. Fix any feasible matrix multiplication exponent
$2<\omega<3$ throughout. Fast polynomial multiplication and multipoint evaluation
are used in their characteristic-two-valid forms~\cite{cantor,bostanSchost}.
Exact rank-revealing linear algebra supplies rectangular solves~\cite{dumas}.

\begin{theorem}[Certified trace completion]\label{thm:main}
Under the supplied-field model, an always-correct randomized algorithm solves
the stated completion problem in expected bit complexity
\begin{equation}\label{eq:main}
 \boxed{\softO\!\left(n+s^\omega+
 n\max(1,\delta+\chi)^{\omega-1}\right).}
\end{equation}
The cost includes fresh setup for the current observation, exact consistency and
dimension computation, and full reconstruction. The algorithm terminates with
correct output for every random choice; the expectation concerns cost only.
\end{theorem}
The bound is uniform over $n\leq N$ for the support in~\eqref{eq:code}.
Hidden factors remain polynomial in $m$; no ambient-length scan is needed.

\subsubsection{From erased coordinates to trace constraints}\label{sec:projection}

Set the erased bits to zero to obtain $a$. A compatible correction has the unique
form $e_p=\beta f_p+w_p$, where $f_p\in\Ftwo$ and $w_p\in W$.
Its off-primary component lies in the coordinate subspace $U_p$ spanned by the
erased off-primary basis values, and vanishes outside $E$. Let
$S_j=\sum_pa_px_p^j$. Characteristic two and~\eqref{eq:code} imply
$S_j=\sum_pe_px_p^j$. Therefore

\begin{equation}\label{eq:cancel}
 d_j:=S_j^2+\beta S_{2j}
   =\sum_{p\in E}(w_p^2+\beta w_p)y_p^j,
 \qquad y_p=x_p^2,\quad 0\leq j<t.
\end{equation}

Both source indices exist because $2(t-1)<r$. The map
$L_\beta(z)=z^2+\beta z$ has kernel $\{0,\beta\}$ and is injective on $W$.
Put $v_p=L_\beta(w_p)$ and $T_p=L_\beta(U_p)$.
The $t$-by-$h$ moment matrix has distinct nodes, hence full possible rank.
If $h\leq t$, the first $h$ moments determine $v$ uniquely. Check all remaining
moments and membership in $T_p$; failure means inconsistency.

Suppose $h>t$. A particular solution $v^0$ is obtained, for example, by setting
$h-t$ coordinates to zero and solving the remaining square Vandermonde system.
The complete affine moment space is

\begin{equation}\label{eq:grs}
 v_p=v_p^0+\lambda_p Q(y_p),\quad \deg Q<s,
 \quad P_E(X)=\prod_{p\in E}(X-y_p),\quad
 \lambda_p=P_E'(y_p)^{-1}.
\end{equation}

\begin{lemma}\label{lem:grs}
Equation~\eqref{eq:grs} parametrizes every solution of the moment equations
uniquely before local membership conditions are imposed.
\end{lemma}
\begin{proof}
Lagrange interpolation implies $\sum_{p\in E}\lambda_py_p^k=0$ for
$0\leq k\leq h-2$: compare the coefficient of $X^{h-1}$ in the interpolation
formula for $X^k$. For $j<t$ and $\deg Q<s=h-t$, each exponent in
$y_p^jQ(y_p)$ is at most $h-2$. Thus these evaluations lie in the homogeneous
moment kernel. Evaluation of degree-$<s$ polynomials is injective on $h$
distinct nodes. Both spaces have dimension $h-t=s$ over $F$, proving equality.
\end{proof}

Let $\Tr:F\to\Ftwo$ be the absolute trace. Its nondegenerate pairing provides
a basis $c_{p,1},\ldots,c_{p,c_p}$ of $T_p^\perp$, where
$c_p=m-\dim_{\Ftwo}T_p$. At an exception position $1\leq c_p\leq m-1$.
Write $Q(X)=\sum_{a=0}^{s-1}\sum_{j=0}^{m-1}x_{a,j}\gamma_jX^a$.
Then $v_p\in T_p$ is precisely the binary affine system

\begin{align}
 Ax&=b,\qquad C=\sum_{p\in E}c_p,\label{eq:traceSystem}\\
 A_{(p,\ell),(a,j)}
   &=\Tr(c_{p,\ell}\lambda_py_p^a\gamma_j),&
 b_{p,\ell}&=\Tr(c_{p,\ell}v_p^0).\label{eq:traceA}
\end{align}

The rank $\rho$ captures dependencies among checks at different positions.
The projected system describes a GRS evaluation space intersected with
position-dependent binary subspaces~\cite{berger,couvreur}.
The affine lift in Subsection~\ref{sec:lift} enforces the original syndromes on
this projected space.

\subsection{Certified cyclic-moment compression}\label{sec:compression}

\subsubsection{The implicit product}\label{sec:product}

Assume $m\geq2$ and $M>0$. Choose $\kappa\in F$ with $\Tr(\kappa)=1$ and form
$K=F[\zeta]/(\zeta^2+\zeta+\kappa)$, of size $q^2$. Some supplied basis value
has trace one, so setup requires only polynomial work in $m$.
Choose distinct $\eta_\ell\in F$, $1\leq\ell\leq m-1$, and put

\begin{equation}\label{eq:tag}
 \xi_\ell=\zeta+\eta_\ell,\qquad z_{p,\ell}=\xi_\ell y_p.
\end{equation}

All $z_{p,\ell}$ are distinct. If $\xi_\ell y_p=\xi_k y_v$, then
$\xi_\ell=u\xi_k$ for $u=y_v/y_p\in F^*$. Comparing $\zeta$ coefficients gives
$u=1$, then $\eta_\ell=\eta_k$, and finally $y_p=y_v$.
These tags avoid collisions among several checks at the same symbol.

Independently sample each $d_{p,\ell}$ uniformly from $K$, including zero. Define

\begin{equation}\label{eq:sketch}
 S_{u,(p,\ell)}=d_{p,\ell}z_{p,\ell}^u\quad(0\leq u<M),
 \qquad B=SA,\quad \widehat b=Sb.
\end{equation}

With $S$ denoting the compressor, set $w_{p,\ell}=c_{p,\ell}\lambda_p$. For absent local indices, use zero weights.
For the product identity, define the cyclic moments:

\begin{align}
 \mu_{\ell,k,e}&=\sum_p d_{p,\ell}w_{p,\ell}^{2^k}y_p^e,
 &0\leq k<m,\quad 0\leq e<N,\label{eq:mu}\\
 \nu_{\ell,e}&=\sum_p d_{p,\ell}b_{p,\ell}y_p^e,
 &0\leq e<N.\label{eq:nu}
\end{align}
\begin{lemma}\label{lem:product}
\begin{align}
 B_{u,(a,j)}&=\sum_\ell\xi_\ell^u
    \sum_{k=0}^{m-1}\gamma_j^{2^k}
       \mu_{\ell,k,(u+a2^k)\bmod N},\label{eq:product}\\
 \widehat b_u&=\sum_\ell\xi_\ell^u\nu_{\ell,u\bmod N}.
 \label{eq:productRhs}
\end{align}
\end{lemma}

\begin{proof}
Expand $\Tr(wy_p^a\gamma_j)=\sum_{k=0}^{m-1}
w^{2^k}y_p^{a2^k}\gamma_j^{2^k}$ in~\eqref{eq:sketch} and exchange finite sums.
The factor $d_{p,\ell}$ is \emph{outside} the Frobenius powers. Since
$y_p^N=1$, only its exponent is reduced modulo $N$; the exponent of
$\xi_\ell$ is not reduced modulo $N$. The right-hand identity follows directly.
\end{proof}

\subsubsection{Selected moments on the geometric support}\label{sec:selected}

Only the moments used in~\eqref{eq:product} are needed. Define
\begin{equation}\label{eq:selectedMoments}
 T_{\ell,k}[u,a]=\sum_p d_{p,\ell}w_{p,\ell}^{2^k}
       y_p^u(y_p^{2^k})^a,
 \qquad 0\leq u<M,\quad 0\leq a<s.
\end{equation}
These are exactly $\mu_{\ell,k,(u+a2^k)\bmod N}$. The code
definition~\eqref{eq:code} supplies the known geometric indices
$y_p=(\alpha^2)^{n-1-p}$. Put $\tau=\alpha^2$ and form
\begin{align}
 H_{\ell,k}(Z)&=\sum_{p\in E}
       d_{p,\ell}w_{p,\ell}^{2^k} Z^{n-1-p},\label{eq:weightPolynomial}\\
 H^b_\ell(Z)&=\sum_{p\in E}
       d_{p,\ell}b_{p,\ell} Z^{n-1-p}.\label{eq:rhsPolynomial}
\end{align}
Both polynomials have degree less than $n$, with zero coefficients at absent
positions or local indices. Direct substitution gives
\begin{equation}\label{eq:geometricIdentity}
 T_{\ell,k}[u,a]=H_{\ell,k}\!\left(\tau^u(\tau^{2^k})^a\right).
\end{equation}
Thus ordinary univariate evaluation at only the requested points returns
\begin{align}
 B_{u,(a,j)}&=\sum_\ell\xi_\ell^u
       \sum_{k=0}^{m-1}\gamma_j^{2^k}T_{\ell,k}[u,a],\label{eq:selectedProduct}\\
 \widehat b_u&=\sum_\ell\xi_\ell^u H^b_\ell(\tau^u).
 \label{eq:selectedRhs}
\end{align}
The diagonal weights remain outside the Frobenius powers. The exception set
$E$ can be arbitrary; the known exponent span of the entire code support is
what bounds the polynomial degree.

\begin{lemma}[Geometric-support product]\label{lem:productCost}
The identical pair $(B,\widehat b)$ can be computed in
$\softO(n+M^2)$ bit operations, including fresh polynomial and evaluation-tree
construction, without scanning the ambient cyclic group.
\end{lemma}
\begin{proof}
For fixed $\ell,k$, there are $Ms$ requested points
$\tau^u(\tau^{2^k})^a$. Generate the $u$ powers and $a$ powers by recurrence,
and the Frobenius steps by repeated squaring. Sort the point encodings,
deduplicate, and retain the map back to the requested entries. This costs
$\softO(Ms)$ bits and leaves $J\leq Ms$ distinct points. Repeated points cause
no difficulty, even when the number of requests exceeds the field size.

Classical univariate multipoint evaluation~\cite{cantor,bostanSchost} costs
$\softO(n+J)$ operations in $K$. Build the degree-$J$ subproduct tree, reduce
$H_{\ell,k}$ modulo its root polynomial, and descend the remainder tree.
The initial reduction accounts for unequal input and output lengths. This
uses arithmetic in $K$ and has no restriction on the characteristic.
Writing the $n$ coefficient slots and scattering the results are included.

There are at most $m(m-1)$ pairs $\ell,k$. Right-hand evaluation at the $M$
points $\tau^u$ costs $\softO(n+M)$ per local index. Combining the values into
the $M$-by-$M$ matrix costs $O(m^2M^2)$ further operations. Hence
\begin{equation}\label{eq:selectedCost}
 T_{\rm prod}=\softO(n+Ms+M^2)=\softO(n+M^2).
\end{equation}
Each field operation costs polynomially many bits in $m$, and $s\leq M$.
All exponents are supplied by their position indices. No discrete-log table
or length-$N$ moment table is constructed.
\end{proof}
The reduction uses the support already specified in~\eqref{eq:code} and
classical forward univariate evaluation. More generally, known support
exponents in a span of length $L$ give a product bound $\softO(L+M^2)$.

\subsubsection{Rank preservation and exact affine certification}\label{sec:certificate}

\begin{lemma}[Rank-loss probability]\label{lem:prob}
For $\rho=\rank_{\Ftwo}A$, the sketch satisfies
$\Pr(\rank_KB<\rho)\leq\rho/q^2$.
\end{lemma}
\begin{proof}
Ranks over $\Ftwo$ and $K$ agree for a binary matrix. If $\rho=0$ the result is
immediate. Otherwise choose $\rho$ independent columns $J$ of $A$. The determinant
of the first $\rho$ rows of $B_J$ is, by Cauchy--Binet,

\begin{equation}\label{eq:det}
 \sum_{|I|=\rho}\det(V_\rho(z)_I)\det((A_J)_I)
       \prod_{i\in I}d_i.
\end{equation}

At least one $A_J$ minor is nonzero. All Vandermonde minors displayed are nonzero
by distinctness of the tagged nodes. Different subsets $I$ give distinct
square-free monomials, so this is a nonzero polynomial of total degree $\rho$.
The polynomial zero bound~\cite{schwartz} over independent uniform $K$ values
gives probability at most $\rho/q^2$. Rank cannot increase under left multiplication.
\end{proof}

Rank condensation is classical; see, for example,~\cite{forbes}. Probability is
used only to bound cost. The following exact test determines acceptance.

Compute a rank-revealing factorization of $B$ over $K$, with rank $r_B$ and
canonical reduced-row-echelon kernel $k_1,\ldots,k_{M-r_B}$. Each kernel vector
has one free coordinate equal to one and its other free coordinates zero.
Accept the coefficient rank only if each $k_i$ is binary and $Ak_i=0$.

\begin{lemma}[Coefficient and affine certificates]\label{lem:certificate}
The coefficient test passes exactly when $\rank B=\rank A$.
After it passes, the compressed affine system determines either the exact
binary projected solution space or a certified inconsistency, using at most one
additional original-system residual test.
\end{lemma}
\begin{proof}
If the test passes, its $M-r_B$ independent kernel vectors lie in $\ker_KA$.
Thus $\rank A\leq r_B$, while $\rank B\leq\rank A$, proving equality.
Conversely, rank equality implies equal coefficient row spaces over $K$.
The unique reduced row-echelon form of the binary row space of $A$ is binary,
so the canonical kernel is binary and annihilated by $A$.

If $Bx=\widehat b$ is inconsistent, the original system is inconsistent.
Otherwise take its canonical offset $x^0$ with free coordinates zero.
If $x^0$ is binary, test $Ax^0=b$. Passing returns the offset and certified
kernel. Failing proves inconsistency because all compressed solutions differ
by certified $A$-kernel vectors. If $x^0$ is nonbinary, a binary solution $x$
would have binary free coordinates. The canonical expansion
$x=x^0+\sum_i x_{f_i}k_i$ adds a binary vector to $x^0$ and cannot remove its
nonbinary coordinate. Thus no binary original solution exists in this case.
\end{proof}

To evaluate $Ak$ without forming $A$, decode $k$ into a polynomial $Q$, evaluate
it at the $h$ nodes, multiply by $\lambda_p$, and apply local trace checks.
This costs $\softO(n)$ bits per vector. On rank preservation there are $\chi$
kernel vectors. Canonical descriptions, including their explicit $M\chi$
entries, are covered by $O(M^\omega)$ fast linear algebra~\cite{dumas}.

\subsubsection{Termination and projected expected complexity}\label{sec:expected}

\begin{theorem}[Projected stage]\label{thm:projected}
The exact projected affine description, or inconsistency with exact coefficient
rank, is computed in expected bit complexity
\begin{equation}\label{eq:projectedBound}
 \softO(n+s^\omega+n\chi).
\end{equation}
\end{theorem}
\begin{proof}
Try the independent diagonal sketch at most twice. Return only after the
coefficient certificate and affine classification. If both coefficient tests
fail, explicitly construct and deterministically solve the original binary
system. This terminates and is correct for every random choice.

Use Lemma~\ref{lem:productCost} for the product;
compressed factorization costs $\softO(M^\omega)$. Put
$p=\rho/q^2\leq M/q^2$. On rank preservation the verification costs
$\softO(n(\chi+1))$. On rank loss it costs at most $\softO(nM)$.
The explicit fallback has $O(nm)$ rows and columns, so its construction and
ordinary elimination cost $\softO(n^3)$, independently of $N$. Since
$M\leq mn$ and $n<q$, the probability-weighted costs satisfy
\begin{equation}\label{eq:fallback}
 p\,\softO(nM)\leq\softO(nM^2/q^2)=\softO(n),\qquad
 p^2\softO(n^3)\leq\softO(n^3M^2/q^4)=\softO(n).
\end{equation}
The two trials contribute only a constant factor. With $M=ms$, these estimates
give the stated bound. If $M=0$, check the constant equations directly. If $m=1$
there are no off-primary bits and only the binary lift is needed.
\end{proof}

Outside the deterministic fallback, the coefficient, point and compressed-matrix
arrays occupy $\softO(n+s^2)$ bits. The final affine system has $O(n+rm)$ rows
and $\chi+\delta$ columns, requiring $\softO(n(\chi+\delta))$ additional bits
when stored explicitly. Peak memory also includes the workspaces of the
polynomial and matrix subroutines. The expectation is over independent uniform
field samples; the reference implementation fixes pseudorandom seeds.

\subsection{Complete recovery algorithms and parameter regimes}\label{sec:trace-complete}

\subsubsection{Exact affine lift to full codewords}\label{sec:lift}

Suppose the projected system is consistent. Inverting $L_\beta|_W$ yields an
injectively parametrized family
$w(\theta)=w^0+\sum_{i=1}^{\chi}\theta_iw^i$, $\theta\in\Ftwo^\chi$.
Every $w_p(\theta)$ belongs to its erased-coordinate space $U_p$.
For the primary correction polynomial $f(X)=\sum_pf_pX^{n-1-p}$, the remaining
original checks require

\begin{equation}\label{eq:targets}
 f(\alpha^j)=T_j(\theta):=
 \beta^{-1}\sum_p(a_p+w_p(\theta))x_p^j,
 \quad 0\leq j<r,\quad f\in\Ftwo[X],\ \deg f<n.
\end{equation}

For each binary Frobenius orbit meeting the check roots, choose a representative
$\varrho$ among those roots and let $g_\varrho$ be its minimal polynomial of
degree $d$. The evaluation image of degree-$<d$ binary polynomials is
$H_\varrho=\operatorname{span}_{\Ftwo}(1,\varrho,\ldots,\varrho^{d-1})$.
Impose affine binary equations requiring its representative target to lie in
$H_\varrho$ and all supplied targets in this orbit to be the corresponding
Frobenius conjugates. A fixed binary projection onto $H_\varrho$, followed by
its coordinate inverse, defines an affine residue modulo $g_\varrho$ on all
$\theta$; the membership equations enforce its validity on feasible $\theta$.
These membership and conjugacy equations are retained in the final affine
system.

Balanced binary CRT combines the residues into an affine $R(\theta)$ with
$\deg R<D$ and modulus $G$. If $D\geq n$, impose zero coefficients in degrees
$n,\ldots,D-1$ and put $f=R$. If $D<n$, introduce the $\delta=n-D$ binary
coefficients of $H$ in

\begin{equation}\label{eq:crt}
 f=R(\theta)+GH,\qquad \deg H<\delta.
\end{equation}

Finally require the coefficient $f_p$ to be zero at every known primary-bit
coordinate. Together with membership, conjugacy and shortening constraints these
form an affine binary system with $\chi+\delta$ variables and $O(n+rm)$ rows.
Exact rectangular elimination returns inconsistency, or one parameter point and
the nullity of this final system.

\begin{lemma}[Bijection of completions]\label{lem:lift}
The feasible final parameters correspond bijectively to compatible codewords
$c=a+w(\theta)+\beta f$. Thus the final nullity is the exact completion dimension.
\end{lemma}
\begin{proof}
Every feasible parameter point preserves off-primary visible bits by membership
in $U_p$, primary visible bits by the coefficient constraints, and all RS checks
by~\eqref{eq:targets}. Conversely, a compatible correction decomposes uniquely
into $w$ and $\beta f$. Its projected component gives a unique $\theta$ by
Lemma~\ref{lem:grs} and the injective certified kernel parametrization.
Binary evaluations necessarily satisfy all membership and conjugacy conditions,
and CRT gives exactly its residue $R$ modulo $G$. If $D\geq n$, degree forces
$f=R$; if $D<n$, binary polynomial division yields a unique $H$ with
$\deg H<\delta$. This proves surjectivity and injectivity.
\end{proof}

\begin{proof}[Proof of Theorem~\ref{thm:main}]
Compute the observed syndromes, moment particular solution, derivative weights,
local annihilators and closure data with fast polynomial algorithms. The total
setup is $\softO(n)$. Generate only the $n$ support points and $r$ check
roots by recurrence from $\alpha$. Repeated squaring of these roots generates
at most $rm$ closure elements, sorted by their field coordinates to identify
orbits. Their minimal polynomials and the balanced product/CRT data have total
degree $D\leq rm$. Syndromes are transposed univariate moments on the $n$
support points. Fast product trees give the particular solution and derivative
weights; local annihilators and coordinate inverses cost polynomial work in $m$
per position or orbit. None of this setup requires a full-field power or
discrete-log table. Apply Theorem~\ref{thm:projected}.
Evaluating the projected offset and $\chi$ directions, their original syndromes,
and the affine CRT residues costs $\softO(n(\chi+1))$.
Construct the $\delta$ columns of $GH$ in $\softO(n\delta)$.
These costs fit the final term below. Write $k=\chi+\delta$.
Here $k=O(nm)$ and the number of final rows is $O(nm)$; a fast rank-revealing
rectangular solve costs $\softO(n\max(1,k)^{\omega-1})$~\cite{dumas},
including coefficient materialization. Given a feasible parameter point,
forming $w(\theta)$ and $R(\theta)$ from their affine representations costs
$\softO(n(\chi+1))$ bit operations, since $D\leq rm$. Forming $f$ and writing
the codeword take a further $\softO(n)$ bit operations, so reconstruction is
covered by~\eqref{eq:main}. Lemma~\ref{lem:lift} establishes the output contract,
and summing the costs proves the theorem.
\end{proof}

\subsubsection{A nonempty growing regime}\label{sec:regime}

The following construction gives masks with growing $s$ and zero projected
nullity.

\begin{proposition}\label{prop:family}
Let $n=N=2^m-1$, $r=2^{m-1}$, $t=2^{m-2}$, and
$s=\lfloor n^a\rfloor$ for any fixed $0<a<1$. For sufficiently large $m$,
there are consistent masks with $h=t+s$ and $\chi=\delta=0$, even though every
symbol loses its primary bit.
\end{proposition}
\begin{proof}
Every exponent in $0,\ldots,2^m-2$ has an $m$-bit representation containing a
zero. Cyclically rotate that zero to the leading position. Doubling modulo
$2^m-1$ effects cyclic rotation, so every binary cyclotomic orbit meets
$[0,2^{m-1})$. Therefore $G=X^n-1$ and $\delta=0$.

Choose any $h$ exception positions. Erase the primary bit everywhere, and at each
exception independently erase one uniformly chosen off-primary basis coordinate.
Use zero visible values to ensure consistency. Each $T_p$ is one of $m-1$
distinct binary lines: $L_\beta$ is injective on $W$. A nonzero $Q$ of degree
less than $s$ gives a GRS evaluation word of weight at least $h-s+1=t+1$.
At any nonzero coordinate at most one of the $m-1$ candidate lines contains
its value. Independence and a union bound over all nonzero $Q$ give

\begin{equation}\label{eq:familyProb}
 \Pr(\chi>0)\leq(2^{ms}-1)(m-1)^{-(t+1)}=o(1).
\end{equation}

Indeed the positive logarithmic term is $O(mn^a)$, whereas the negative term
has order $n\log(m-1)$. This proves existence.
\end{proof}
For $n=\Theta(N)$ and polylogarithmic $\chi,\delta$, Theorem~\ref{thm:main}
gives $\softO(n+s^\omega)$. Taking $a=1/3$ yields $\softO(n)$ for any fixed
feasible $\omega<3$.

\subsubsection{A genuinely shortened family}\label{sec:shortFamily}

\begin{proposition}\label{prop:shortFamily}
Let
\begin{equation}\label{eq:shortFamily}
 n=2^\ell-1,\quad m=4\ell,\quad N=2^{4\ell}-1,\quad
 r=2^{\ell-1},\quad t=2^{\ell-2},\quad
 s=\lfloor n^a\rfloor,
 \qquad 0<a<1.
\end{equation}
For sufficiently large $\ell$, there are consistent masks with $h=t+s$ and
$\chi=\delta=0$, with the primary bit erased at every position and one further
off-primary bit erased at each exception.
\end{proposition}
\begin{proof}
Every positive odd $j<r$ has a distinct binary cyclotomic orbit of length $m$.
To see this, represent exponents modulo $2^m-1$ by cyclic binary strings of
length $m$. Such a $j$ has a one at bit zero, and all its ones lie below bit
$\ell-1$. Its cyclic zero run immediately before bit zero has length at least
$m-\ell+1$, while each internal zero run has length less than $\ell$.
This is the unique longest run. A rotation preserving the string must fix this
run, hence is trivial. A rotation giving another odd $j'<r$ must put the end of
this same run immediately before bit zero, so $j'=j$. Every positive even
$j<r$ belongs to one of these odd orbits. Including the orbit of zero gives
\begin{equation}\label{eq:shortClosure}
 D=1+mr/2\geq n,\qquad \delta=0.
\end{equation}
Choose the additional erased coordinate independently at each exception as in
Proposition~\ref{prop:family}. The same union bound~\eqref{eq:familyProb} tends
to zero: $ms=O(n^a\log n)$, while
$(t+1)\log(m-1)=\Theta(n\log\log n)$. Hence a mask with $\chi=0$ exists.
Zero visible values give consistency; Lemma~\ref{lem:lift} then gives a unique
completion.
\end{proof}
For $a=1/3$, $s^\omega=o(n)$ and $N=\Theta(n^4)$, yet
Theorem~\ref{thm:main} gives $\softO(n)$ for complete decoding.
The specified explicit projected route has bound $\softO(n^{4/3})$ on this same
family. These compare the upper bounds of the specified routes; the theorem
also covers shortened lengths with arbitrary masks through its nullity terms.

\subsection{Complexity comparisons and related methods}\label{sec:trace-comparison}

All comparisons start with the supplied field, the erasure mask and the visible
bits, and return inconsistency or a full compatible codeword with the exact
binary completion dimension. Construction of the representation required by a
solver is included. For both lengths, the explicit and structured constructions below use
$\softO(n)$ setup. Unless stated otherwise, the displayed comparison uses
polylogarithmic $\chi,\delta$ and $C=\softTheta(n)$, for any $n\leq N$.

\subsubsection{Explicit formulations}\label{sec:explicit}

An explicit original binary parity system has both dimensions $\softO(n)$;
modern fast exact linear algebra gives $\softO(n^\omega)$.

A stronger comparator first uses~\eqref{eq:grs} and explicitly constructs $A$.
For each row and each degree $a$, nondegeneracy of the trace pairing implies
at least one nonzero entry among its $m$ basis columns, since
$c_{p,\ell}\lambda_py_p^a\ne0$. Therefore

\begin{equation}\label{eq:nnz}
 Cs\leq\nnz(A)\leq Cms.
\end{equation}

The explicit input size is $\softTheta(ns)$. Fast rank algorithms for explicit
matrices are available~\cite{cheung}. A full affine description can be obtained
by applying the Vandermonde compressor to the $M$ columns of $A$. For each
column, absorb the random diagonal into its entries $a_i$. Transposed multipoint
evaluation computes the $M$ moments $\sum_{i=1}^{C}a_i z_i^u$, for $0\leq u<M$,
in $\softO(C+M)$ field operations. Over all $M$ columns this costs
$\softO(CM+M^2)$; the subsequent $O(M^\omega)$ factorization absorbs the $M^2$
term. Adding certification and the affine lift gives an explicit projected
baseline of $\softO(ns+s^\omega)$ in the low-nullity regime.

For $s=\Theta(n^a)$ the two upper-bound exponents are

\begin{equation}\label{eq:exponents}
 \max(1+a,a\omega)\quad\hbox{and}\quad\max(1,a\omega).
\end{equation}

The cyclic-moment route has the smaller exponent for $0<a<1/(\omega-1)$.
At $a=1/3$, it improves the explicit projected bound from $\softO(n^{4/3})$
to $\softO(n)$ by avoiding the matrix construction cost in~\eqref{eq:nnz}.

\paragraph{The closest bit-erasure precedent.}
Moon--Budge~\cite{moon}, Section 4 and Algorithm 1, work with the original
$\nu$ erased-bit variables, beginning with $f=r$ trace rows and appending
Frobenius rows. On proceedings page 1786 they give the operation estimate
$O(\tfrac72 f^2+f\nu+\ell\nu^2)$, where $\ell$ counts appended rows.
On the family in
Proposition~\ref{prop:family}, $\nu=n+h=\Theta(n)$ and $\nu-f=\Theta(n)$;
full column rank needs $\ell\geq\nu-f$. Their printed expression then has
soft-cubic scale. Replacing their full explicit system's elimination with modern
fast algebra gives the stronger $\softO(n^\omega)$ comparator already included.
Their separate approximately quadratic suggestion for small
$\Delta=\nu-f$ is described as suboptimal in recovery and is not fully specified
in that article. Small $s=h-\lceil r/2\rceil$ does not imply small $\Delta$.

\subsubsection{Structured solvers from the same erasure mask}\label{sec:structured}

The deterministic algorithms of Khichane--Neiger~\cite{khichane}, Problems 1--2
and Theorem 1.1, take explicit generators $U,V$ for a supported invertible
displacement operator $\phi$, with $\phi(H)=UV^{\mathsf T}$.
For an $R$-by-$L$ matrix and generator length $\alpha_d\geq1$, they solve a
linear system, compute its exact rank, and return a compact nullspace basis in
$\softO(\alpha_d^{\omega-1}(R+L))$ field operations. The algorithms apply to
rectangular and rank-deficient matrices over $\Ftwo$. The following construction
specializes this result to the erasure mask.

\begin{proposition}[A mask-derived structured baseline]\label{prop:mosaic}
Let $b_{\rm run}$ be the total number of maximal erased intervals, counted
separately in each bit plane in coefficient order. Under the supplied-field
model, existing structured linear algebra yields deterministic full completion,
including the exact binary dimension, in
\begin{equation}\label{eq:mosaicBound}
 T_{\rm mosaic}=\softO\!\left(n(b_{\rm run}+2m)^{\omega-1}\right).
\end{equation}
This is a specialization of the cited solver through the following construction.
\end{proposition}
\begin{proof}
Put $g(X)=\prod_{j=0}^{r-1}(X-\alpha^j)$. The check equations in~\eqref{eq:code}
are equivalent to $c(X)=g(X)u(X)$ with $\deg u<n-r$. Let $T$ be the binary
convolution matrix for multiplication by $g$, and select its visible rows to
obtain $H_{\rm vis}z=y_{\rm vis}$. Here $L=m(n-r)$ and $R$ is the number of
visible bits. If $R=0$, take the zero codeword and return dimension $L$.
Otherwise, order the rows by bit plane and increasing coefficient degree,
and the columns by input bit plane and degree.

Let $q_{\rm vis}$ count the maximal visible intervals in all bit planes.
Then $q_{\rm vis}\leq b_{\rm run}+m$, and $H_{\rm vis}$ is a mosaic Toeplitz
matrix with $q_{\rm vis}$ row blocks and $m$ column blocks. For nilpotent
downshifts $Z_R,Z_L$, the Stein displacement
\begin{equation}\label{eq:mosaicStein}
 \phi(H_{\rm vis})=H_{\rm vis}-Z_RH_{\rm vis}Z_L^{\mathsf T}
\end{equation}
vanishes outside the $q_{\rm vis}$ block-start rows and $m$ block-start
columns. First take the boundary columns, then the boundary rows with those
columns zeroed. This gives generators of length
$\alpha_d\leq q_{\rm vis}+m\leq b_{\rm run}+2m$ without forming the full matrix.
The operator is invertible because the shifts are nilpotent, and is the
Toeplitz-like Stein operator supported in~\cite[Section 3.1]{khichane}.

Constructing $g$, its binary multiplication coefficients and the interval lists
costs $\softO(n)$ bits. Writing the generators costs
$\softO(\alpha_d(R+L))$, using coefficient lookup for each boundary entry.
The cited solve and rank computation cost
$\softO(\alpha_d^{\omega-1}(R+L))$, absorbing generator construction.
Multiplication by nonzero $g$ is injective, so the exact completion dimension is
$L-\rank H_{\rm vis}$. A solution yields the full codeword by fast multiplication
$gu$ in $\softO(n)$ bits. Since $R+L=O(mn)$, these costs give~\eqref{eq:mosaicBound}.
No projected kernel extraction or binary CRT lift is required for this route.
\end{proof}

For polylogarithmic $b_{\rm run}$, the convolution route is quasi-linear.
Its boundary generators give an upper bound on the displacement rank.

One can instead apply the same solver directly to the projected matrix $A$.
Suppose supported generators of length $\alpha_d$ can be built from the current
mask in bit cost $T_{\rm gen}$. The solver returns a projected offset, rank and
a compact $M$-by-$\chi$ kernel basis. Its output generators have length at most
$\alpha_d+1$~\cite[Theorem 1.1]{khichane}. Extracting its $\chi$ columns by
structured matrix--vector products has the available upper bound
$\softO((\alpha_d+1)(M+\chi)\chi)$.
Using the explicit affine lift of Subsection~\ref{sec:lift} then gives
\begin{equation}\label{eq:projectedStructured}
\begin{split}
 T_{\rm str}=\softO\!\big(&n+T_{\rm gen}
 +\alpha_d^{\omega-1}(C+M)\\
 &+(\alpha_d+1)(M+\chi)\chi
 +n\max(1,\chi+\delta)^{\omega-1}\big).
\end{split}
\end{equation}
For the final lift $Jz=d$, the completion dimension is
$\chi+\delta-\rank J$. Here the kernel basis is expanded column by column for
the affine lift. In the low-nullity regime,
\eqref{eq:projectedStructured} simplifies to
$\softO(n+T_{\rm gen}+n\alpha_d^{\omega-1})$. Thus near-linear construction of
polylogarithmic-length generators would match our quasi-linear regime.

The cyclic-moment identity~\eqref{eq:product} computes the compressed system
through Lemma~\ref{lem:productCost} in $\softO(n+M^2)$.
Combining it with certification and the affine lift gives
the complete bound in~\eqref{eq:main}. Table~\ref{tab:costs} summarizes the five
routes: cyclic moments remove the explicit $ns$ construction term, while the
structured routes are parameterized by $b_{\rm run}$, $\alpha_d$ and $T_{\rm gen}$.

\begin{table}[t]
\centering
\small
\begin{tabular}{p{.34\linewidth}p{.58\linewidth}}
\toprule
Route & Complete bit cost \\
\midrule
Explicit projected compression & $\softO(ns+s^\omega)$ (expected) \\
Visible-run convolution & $\softO(n(b_{\rm run}+2m)^{\omega-1})$ \\
Structured projected system & $\softO(n+T_{\rm gen}+n\alpha_d^{\omega-1})$ \\
Certified selected moments & $\softO(n+s^\omega)$ (expected) \\
Weighted normal equations & $\softO(n+s^\omega)$ (expected) \\
\bottomrule
\end{tabular}
\caption{Matched completion costs for any $n\leq N$, $C=\softTheta(n)$ and
polylogarithmic $\chi,\delta$. The structured projected row assumes supported
generators of length $\alpha_d$ constructed at cost $T_{\rm gen}$.}
\label{tab:costs}
\end{table}

\subsubsection{A classical alternative with the same bound}\label{sec:classical-alternative}

Random weighted normal equations are another way to compress the projected
system~\cite[Lemmas 2.3--2.4]{alonYuster}. The fast assembly needed here follows
from ordinary multipoint evaluation. To see the representation explicitly,
index a row of $A$ by $i=(p,\ell)$ and a column by $j=(a,h)$. Put
$\tau=\alpha^2$, $e_i=n-1-p$, and, for $0\leq k<m$, set
\begin{equation}\label{eq:gramRepresentation}
 u_{i,k}=(c_{p,\ell}\lambda_p)^{2^k},\qquad
 v_{j,k}=\gamma_h^{2^k},\qquad z_{j,k}=\tau^{a2^k}.
\end{equation}
The trace formula gives $A_{i,j}=\sum_k u_{i,k}v_{j,k}z_{j,k}^{e_i}$.
For independent diagonal weights $d_i$ in $\GF(q^2)$, form
\begin{equation}\label{eq:gramPolynomials}
 P_{k,t}(X)=\sum_i d_i u_{i,k}u_{i,t}X^{e_i},\qquad
 (A^{\mathsf T}DA)_{j,j'}=
 \sum_{k,t}v_{j,k}v_{j',t}P_{k,t}(z_{j,k}z_{j',t}).
\end{equation}
There are $m^2$ polynomials of degree $<n$. Accumulating their coefficients,
forming evaluation points, and evaluating them costs $\softO(n+M^2)$,
with factors polynomial in $m$ suppressed as before. The analogous transposed
sum constructs $A^{\mathsf T}Db$ within this cost.

For $\rho=\rank A$, Cauchy--Binet on independent columns bounds the probability
of rank loss by $\rho/q^2$. A canonical kernel of $A^{\mathsf T}DA$ is certified
by testing that its vectors are binary and annihilated by $A$. Since
$\ker A\subseteq\ker(A^{\mathsf T}DA)$, acceptance proves equal ranks.
The corresponding binary offset and original residual give exact affine
classification. Certification has cost $\softO(n(\chi+1))$ on rank-preserving
trials. A failed trial has certification cost at most $\softO(nM)$.
Two independent attempts followed by explicit deterministic fallback therefore
have expected projected cost $\softO(n+s^\omega+n\chi)$: the failure-weighted
certification and fallback costs are $\softO(nM^2/q^2)$ and
$\softO(n^3M^2/q^4)$, both $\softO(n)$ because $M\leq mn$ and $n<q$.
Adding the same affine lift gives exactly~\eqref{eq:main}.

Thus the tagged Vandermonde sketch is one construction attaining the displayed
bound. Weighted normal equations attain the same bound through the explicit
trace-product specialization above. The preconditioning and evaluation
principles are classical; the complete decoder analysis concerns their
specialization and the parameters governing reconstruction.

\subsubsection{Other structured methods and decoding interfaces}\label{sec:interfaces}

Fast displacement solvers~\cite{bjs,bjms,khichane} and
recurrence-based products and solvers~\cite{desa} have running times
parameterized by the chosen displacement or recurrence representation.
Skew interpolation~\cite{bartz} uses different evaluation and module structures.
Our natural coefficient kernel is only $\Ftwo$-linear, not generally $F$-linear.
For example in $\GF(16)$ modulo $X^4+X+1$, with nodes
$(1,8,12,10,15)$, $\lambda=y$ and mandatory checks $\Tr(yQ(y))=0$,
$Q=2+4X$ has all-zero check vector, while $2Q=4+8X$ has vector
$(1,1,0,0,0)$. Integers here encode polynomial-basis field elements.
This example distinguishes the binary coefficient space from an $F$-linear
module.

\paragraph{Ordinary decoding, repair, and sampling.}
Fast GRS/alternant decoding~\cite{tang} uses distinct symbol locators. In the
RS binary image, bit-basis weights accompany repeated locators at each symbol.
Trace-based robust repair~\cite{kim} uses fixed helper trace functionals to
recover specified erased symbols; the present problem instead has
position-dependent checks and asks for the full affine completion space.
The family in Proposition~\ref{prop:family} has no fully visible symbols and thus
falls outside ordinary whole-symbol erasure interpolation.

Uniform row sampling may match the bound on well-spread masks. Our compression
works without a row-spread assumption; Appendix~\ref{app:sampling} constructs
full-rank masks with a rare check that uniform sampling must detect.

\subsection{Reference verification and reproducibility}\label{sec:verification}

The reference implementation evaluates moments by direct summation and uses
schoolbook polynomial arithmetic and ordinary exact elimination. It checks the
algebraic identities, certificates and completions. The complexity bound uses
fast polynomial and matrix routines in place of these reference primitives.

The decoding suite contains 587 complete configurations: 512 tiny $\GF(4)$
cases, 56 random small-field cases, 16 synthetic $\GF(256)$ QR-block masks,
and three growing-family instances. Their outcomes are 237 unique, 247 ambiguous,
and 103 inconsistent. Each configuration is compared with the previous exact
decoder and with independently formulated full binary generator constraints,
including returned nullity. Auxiliary checks are reported separately: 461
extension-arithmetic checks, 24 explicit-versus-moment product identities,
24 projected affine-space comparisons, and four deliberately zero-diagonal
failure/fallback checks. Two further decoding witnesses appear in
Appendix~\ref{app:sampling}. The suite tests algebraic decoding with supplied
erasure masks and correct visible bits.

A standalone certificate program, independent of the decoder modules,
enumerates every binary $3\times2$ matrix and every diagonal in $\GF(16)^3$
for three distinct Vandermonde nodes $(1,2,4)$. This gives 262,144
matrix/diagonal cases: 240,256 certify rank and 21,888 reject rank loss.
For accepted coefficient matrices, all 1,922,048 binary right-hand-side cases
match independent enumeration of the four binary candidate vectors. There are
zero false rank acceptances and zero wrong affine classifications. The maximum
rank-loss probabilities for ranks $0,1,2$ are $0,1/16,31/256$, respectively,
within $\rho/16$. These abstract certificate instances are reported separately
from the decoding suite.

The accompanying reproducibility bundle contains the reference programs, their
local dependencies, the certificate checker, and the recorded JSON outputs.

\paragraph{Geometric-support product.}
A separate suite checks 568 complete configurations against independent binary
generator constraints: 236 unique, 247 ambiguous and 85 inconsistent. Of these,
296 use the geometric-support product; the others have constant projection.
The suite follows earlier mask designs and is reported separately. It includes
100 product/remainder-tree evaluations compared with independent Horner
evaluation, 16 compressed products compared with explicit multiplication,
direct selected moments and full cyclic tables, 16 projected affine-space
comparisons, and eight forced fallback cases. Eight product cases contain
repeated evaluation points. Table-free product checks over $\GF(2^{12})$,
$\GF(2^{16})$ and $\GF(2^{32})$, and 60 nonconstant-grid identities across all
their Frobenius directions, test the large-field algebra; these are not complete
large-field decodes. One incorrect geometric-support annotation is rejected.
The evaluation tree uses schoolbook polynomial kernels. The asymptotic bound
uses classical fast multiplication and division in their place.

\subsection{A QR-code recovery example}\label{sec:qr-example}

This illustration uses the trace algorithm of this appendix. For its mask,
the ordinary affine-list reduction has $v=26$, $d=9$ and maximum local
dimension $b=8$, so $v>2^b(d-1)$ does not hold. It illustrates the original
partial-bit completion task and verifies the trace reconstruction; it does
not test the parameter guarantee of Theorem~\ref{cor:dimension-sensitive}.

\begin{figure}[H]
\centering
\includegraphics[width=\linewidth]{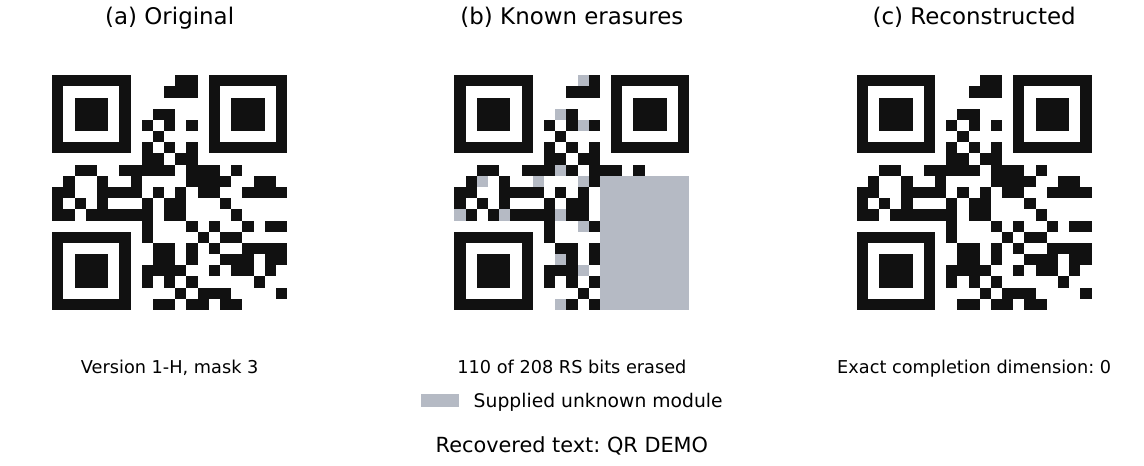}
\caption{Recovery of a version 1-H QR symbol under a supplied module-erasure mask.
Grey marks the 110 unknown RS modules. The original and reconstructed grids agree
at every module.}
\label{fig:qr-example}
\end{figure}

We encode \texttt{QR DEMO} in byte mode using Nayuki's QR generator~\cite{nayuki},
fixing version 1, error-correction level H, and QR mask pattern 3.
The $21\times21$ symbol contains one RS block with $(n,k,r)=(26,9,17)$.
Before decoding, we fix a position-based erasure mask: bytes 0--11 are erased
completely, and bit 0 is erased in each of bytes 12--25.
This removes 110 of the 208 RS bits, leaving 98 visible bits.
The corresponding modules are marked grey in Figure~\ref{fig:qr-example};
all function modules, including the finder and format patterns, remain visible.
The recovery process receives only the observed grid, the erasure locations,
and the QR parameters.

For primary coordinate $\beta=1$, the projection has $h=12$, $s=3$, and $M=24$.
Its rank is 11, leaving a 13-dimensional projected kernel.
The certified sketch succeeds on its first attempt; the subsequent affine lift
has dimension zero and returns the unique complete codeword.
An independent implementation constructs the systematic binary RS generator
using shift-and-XOR field arithmetic and polynomial division. Its $98\times72$
visible-bit system has rank 72 and gives the same codeword and completion dimension
(Table~\ref{tab:qr-example}). The recovered codeword matches all 26 original
bytes, and ZXing-C++~\cite{zxing}, version 3.2.2, reads \texttt{QR DEMO}
from the reconstructed image. This constructed example illustrates exact
completion with a known grid and supplied erasure mask.

\begin{table}[H]
\centering
\small
\begin{tabular}{lc}
\toprule
Quantity & Value \\
\midrule
RS block $(n,k,r)$ & $(26,9,17)$ \\
Erased / visible RS bits & $110\,/\,98$ \\
Fully / partially erased bytes & $12\,/\,14$ \\
$(h,s,M)$ & $(12,3,24)$ \\
$(\rho,\chi,\delta)$ & $(11,13,0)$ \\
Independent system: size; rank & $98\times72$; $72$ \\
Exact completion dimension & $0$ \\
Codeword bit / grid module mismatches & $0\,/\,0$ \\
\bottomrule
\end{tabular}
\caption{Exact checks for the QR recovery example. This example is additional
to the 587 configurations in Subsection~\ref{sec:verification}.}
\label{tab:qr-example}
\end{table}
\FloatBarrier

\section{Full rank without a row-spread guarantee}\label{app:sampling}

We examine whether full column rank is sufficient for uniform row sampling
to preserve rank.

Let $m$ be even, $n=2^m-1$, $h=n/3$, $s=\lfloor n^{1/3}\rfloor$, and
$r=2(h-s)$. For sufficiently large $m$, $r\geq2^{m-1}$, so $\delta=0$ by
the orbit argument. Take $\beta=1$ and a polynomial basis whose primary
coordinate is $1$. Let $E$ be the multiplicative subgroup of order $h$ in the
$y$ nodes. Then $P_E=X^h-1$, $h$ is odd, and $\lambda_p=y_p$.

Initially erase all off-primary bits at $E$ and the primary bit everywhere.
The mandatory check is $\Tr(v_p)=0$, since
$L_1(W)=\ker\Tr$. The mandatory matrix $A_0$ has a nonzero kernel:
each $Q(X)=a+a^2X$ gives $v_p=ay_p+(ay_p)^2$, of trace zero.
For $s\geq2$ these constitute an injective $m$-dimensional family.

The weight and union-bound proof of Proposition~\ref{prop:family}, now using
this $h$ and $t=h-s=\Theta(n)$, shows existence of a one-off-primary-erasure mask
whose full projected matrix has rank $M$. At each position, it adds $m-2$
individual visible-coordinate checks to the mandatory trace check. Greedily
retain only $\chi_0=M-\rank A_0$ independent added checks and erase all other
off-primary coordinates. At least one off-primary bit remains erased at every
position in $E$, so $h,s$ stay unchanged. The retained checks on $\ker A_0$
form an isomorphism onto $\Ftwo^{\chi_0}$. Some nonzero $Q$ therefore violates
exactly one retained check while satisfying all mandatory checks.

In the natural basis of mandatory traces and retained coordinates, $Ax$ has
weight one among $C=h+\chi_0=\Theta(n)$ rows. In any independently chosen local
annihilator bases, it is nonzero at only that same symbol and has weight at most
$m-1$. Thus full column rank does not imply a constant row-spread parameter.
In the natural basis, uniformly sampling with replacement needs $\Omega(C)$
draws to hit the critical row with fixed positive probability.

Two recorded decoding instances have $(n,r,h,s,M,C)=(63,36,21,3,18,30)$ and
$(255,158,85,6,48,109)$. They retain 9 and 24 additional checks respectively.
Both have $\chi=\delta=0$, a nonzero coefficient vector with one nonzero check,
and a uniquely reconstructed zero codeword. They are separate from the 587
complete configurations reported in Subsection~\ref{sec:verification}.

\section{Additional affine-list comparisons and verification}\label{app:affine-details}
\subsection{Affine-list formulations}\label{sec:affine-comparison}

\begin{proposition}[A growing comparison family]\label{aff:prop:family}
Let $k\geq2$, $L=2^k$, $m=4k$, and
\begin{equation}\label{aff:eq:family}
 n=v=L^4-1,\qquad d=L^3/4,\qquad r=n-d,\qquad b_p=k.
\end{equation}
Every choice of local erased $k$-dimensional coordinate subspaces satisfies
Corollary~\ref{aff:cor:uniform}. Complete recovery has deterministic bit cost
$\softO(n)$, including exact dimension.
\end{proposition}
Indeed $(2L-1)(d-1)<L^4-1$, and $m=O(\log n)$. This family is a low-rate
theoretical RS family. Its $k=2$ member has $(n,r,d)=(255,239,16)$;
these are not standard QR block parameters.

The following are complete upper bounds for specified routes on this family.
The explicit linear systems use rectangular exact elimination~\cite{dumas}.
The two list-based rows are derived combinations of the cited tools.
\begin{center}
\small
\begin{tabular}{p{.68\linewidth}l}
\toprule
Route & Upper bound \\
\midrule
Explicit erased-bit parity system & $\softO(n^\omega)$ \\
Explicit visible-bit message system & $\softO(nd^{\omega-1})$ \\
Explicit lists, interpolation basis, generic roots, verification & $\softO(nL^\omega)$ \\
Additive interpolation, generic roots, verification & $\softO(nL)$ \\
Additive interpolation and affine-basis lifting & $\softO(n)$ \\
\bottomrule
\end{tabular}
\end{center}
For the explicit-list row use $Y$-degree $2L$ and coefficient bounds
$\deg Q_j<n-j(d-1)$. There are $(2L+1)(n-L(d-1))>nL$ variables, $nL$
evaluation constraints, and shift sum $L(2L+1)(d-1)=O(nL)$.
Theorem 1.5 of~\cite{jnsv} gives $\softO(nL^\omega)$ interpolation.
The root representation of~\cite[Theorem 1.2]{nrs} at precision $n$ costs
$\softO(nL)$ in characteristic two, including its stated deterministic
finite-field root bound. Remove a common $X$ power first if necessary.
The weighted degree is $<n$. A root cluster cannot have an unconstrained
coefficient below degree $d$: that would give at least $|F|>2L$ polynomial
roots of degree $<d$, contradicting the $Y$-degree bound. Thus at most $2L$
candidate polynomials need full verification, also costing $\softO(nL)$.
After deduplication, no accepted polynomial means inconsistency; otherwise
the exact binary dimension is the base-two logarithm of the accepted count.
For the additive-interpolation row the same reasoning uses $Y$-degree $L$;
the extra factor $L$ comes from generic extraction and candidate verification.

Materializing lists costs $\Theta(nL)$ entries, but this is a cost of that
representation, not a lower bound for compressed input. For fixed $b$,
explicit lists have bounded size and these generic routes are already
quasi-linear. Fragmentation of one natural mask representation also does
not exclude a shorter structured representation.

Bit-level candidate lists~\cite{jiang}, generalized subspace subcodes~\cite{berger},
and linearized interpolation with affine solution spaces~\cite{gx} are
prior ingredients. The RS construction in~\cite[Section 4.1]{gx} uses
base-field evaluation points and extension-field symbols; its stated
interface cannot be obtained here merely by setting the base field to
$\Ftwo$. Direct folding into blocks of $s$ symbols gives lists of size
$\ell=L^s$. The sufficient full-agreement radius in
\cite[Theorem 4.1]{gg} would require
$\ell\leq a(1-R-a/s)\leq s/4$ for $0<a<s$ and rate $R\geq0$.
This excludes that direct substitution, while leaving implicit adaptations
as a separate question.

The table compares these specified formulations, including their input
construction and complete output. Writing a full codeword requires
$\Omega(n)$ symbol writes. Theorem~\ref{thm:multiplicity} extends the
affine-list range to every $v>2^b(d-1)$, with explicit gap dependence.

Theorem~\ref{cor:dimension-sensitive} refines that estimate using the
actual local dimensions. Proposition~\ref{prop:dimension-family} separates
its guarantee from the uniform multiplicity bound. Both estimates use
the same additive construction and include exact affine completion.

\subsection{Affine-list verification}\label{aff:sec:verification}

The reference extraction uses coefficient residues, an independently solved
binary initial-value system, doubling lifts, and exact final intersection.
An earlier verification file records 63 complete small affine-list comparisons
with a full message-bit elimination oracle: 60 random inputs (34 unique,
21 inconsistent, 5 ambiguous) and three constructed nonconstant spaces
of dimensions 1, 2, and 3. Three additional polynomial checks force minimum
Frobenius indices 1, 2, and 3, a nonzero exponent residue, and a bad first
expansion point. Those are specialized extraction checks, not three more
complete decoding inputs.

The weighted condition covers inputs missed by the uniform sufficient
condition even after selecting subsets. For example, take $F=\GF(16)$,
$v=15$, $d=3$, two lists of dimension zero, four of dimension one, and nine
of dimension four. The six smallest lists give $w=6$, $B=1$, and
\begin{equation}\label{aff:eq:mixed}
 2(d-1)=4<6,\qquad 2w-\sum_{p\in I}b_p=8>3(d-1)=6.
\end{equation}
No subset meets the uniform condition: for dimensions $0,1,2,3,4$ the
available point counts are $2,6,6,6,15$, whereas strict thresholds are
$2,6,14,30,62$. The accompanying mixed-mask check uses this profile in
36 complete affine-list problems (12 unique, 12 inconsistent, 12 ambiguous)
and compares the exact output dimension with full binary elimination.
The ambiguous cases use a degree-two direction vanishing at the two
zero-dimensional lists. They therefore also check nonconstant solutions.
This profile also has an elementary solution: eliminate its two exact
evaluations first, then intersect affine constraints on one field parameter.
The example verifies the extended criterion rather than a separation from
that classical reduction.

The programs use dense reference arithmetic to check algebraic correctness.
The asymptotic bounds follow from the reductions to fast polynomial and
interpolation-basis kernels.

A separate self-contained multiplicity reference checks 31 complete
affine-list instances outside the multiplicity-one uniform condition:
20 unique, 8 inconsistent, and 3 ambiguous. One is the equality construction
of Proposition~\ref{prop:sharpness}, with $b=1$ and exact dimension two;
multiplicity two recovers it. Six further RS inputs are compared with an
independent original parity-and-visible-bit system, including complete
codeword synthesis. Six additional full reductions use two wholly visible
symbols, nontrivial column multipliers, and a nonzero syndrome and
particular correction; their final outputs match the original binary system.
Three extraction-only checks force an extension point
using $D_0=X^{|F|}+X$, with minimum Frobenius indices zero, one, and two.
All checks pass. The six earlier sharpness-oracle checks are archived
separately. These counts are distinct from the original 587 configurations
and the QR example.

A dimension-sensitive refinement is checked in a further 32 complete affine-list
instances (16 unique, 8 ambiguous, 8 inconsistent) and eight complete RS inputs
(six unique, two inconsistent), against independent binary elimination.
Five specialized checks cover the factored expansion-point construction at
minimum Frobenius indices zero through four; three more compare dense and
factored interpolation. All pass. A separate set of 5760 arithmetic checks
verifies the coefficient counts and the least admissible multiplicity.
These are correctness checks with dense arithmetic, rather than timing
measurements of the fast kernels.

\end{document}